\documentclass[%
reprint,
twocolumn,
groupedaddress,
amsmath,amssymb,
prx,
]{revtex4-1}
\usepackage{graphicx}
\usepackage{hhline}
\usepackage{multirow}
\usepackage{color}
\usepackage{times}
\usepackage{url}
\usepackage{tikz}
\usepackage{tikz-feynman}
\usepackage{dsfont}
\usepackage{mathtools}
\usepackage{dcolumn}
\usepackage{setspace}
\usepackage{ulem}
\usepackage{physics}
\usepackage{comment}
\usepackage{hyperref}
\usepackage{bbm}
\usepackage[bottom]{footmisc}

\usepackage[toc,page,titletoc]{appendix}
\usepackage{amsfonts}

\begin{document}
	\title{From Two-Band Topology to Single-Band Quantum Geometry}
	
\author{Chiranjit Mondal}
\email{mondalc@ornl.gov}
\affiliation{Center for Nanophase Materials Science, Oak Ridge National Laboratory, Oak Ridge, Tennessee 37831, USA}
\author{Liangbo Liang}
\affiliation{Center for Nanophase Materials Science, Oak Ridge National Laboratory, Oak Ridge, Tennessee 37831, USA}
\author{P Ganesh}
\affiliation{Center for Nanophase Materials Science, Oak Ridge National Laboratory, Oak Ridge, Tennessee 37831, USA}
\author{Tom Berlijn}
\email{berlijnt@ornl.gov}
\affiliation{Center for Nanophase Materials Science, Oak Ridge National Laboratory, Oak Ridge, Tennessee 37831, USA}

	\date{\today}

\begin{abstract}
Euler topology is defined collectively for a real two-band subspace, whereas experimentally accessible Fermi-surface responses are governed by the quantum geometry of individual energy bands. 
We show that in space-time-inversion-symmetric two-band systems with chiral symmetry, the Euler curvature imposes a pointwise lower bound on the quantum metric of each constituent band. 
Chiral symmetry partitions the non-Abelian quantum metric between the two bands, relating a collective topological constraint 
to Fermi-surface transport. Using a minimal quadratic-band-touching model, we show that the quantum metric near an Euler-charged node is irreducible, and contrast this with an Euler-trivial nodal-line system in which the metric can be tuned to zero. \textit{First-principles} calculations for AB-stacked bilayer graphene, where the two valleys carry opposite Euler charges, show an enhanced nonlinear geometric valley Hall response.
Our results identify Euler-nontrivial materials as a platform for quantum-metric-driven transport near band touchings, even when the Berry curvature vanishes identically.
	\end{abstract}
	\date{\today}
	 \maketitle

\section{Introduction}
Topology and quantum geometry have emerged as central concepts for understanding the properties of Bloch electrons in crystalline solids \cite{PhysRevLett.45.494, PhysRevLett.71.3697, RevModPhys.82.1959, RevModPhys.82.3045, RevModPhys.83.1057, RevModPhys.88.035005, PhysRevLett.95.146802, PhysRevLett.96.106802, PhysRevLett.95.226801, Narang2021}. The quantum geometric tensor characterizes the geometry of Bloch wave functions in momentum space. Its imaginary part defines the Berry curvature and underlies conventional topological responses, while its real part defines the quantum metric, which measures the distance between nearby quantum states \cite{Yu2025, Verma2026, PhysRevB.104.045103, PhysRevLett.131.240001, 10.1093/nsr/nwae334, PhysRevB.104.045104}. In recent years, the quantum metric has been shown to play a central role in diverse phenomena including superfluid weight in flat-band superconductors, exciton dynamics, nonlinear optical responses, and orbital magnetic effects \cite{PhysRevX.10.041041, Ahn2022, Yu2024, Torma2022}.

In systems possessing space--time inversion symmetry ($\mathcal{I}_{st}$), the Bloch Hamiltonian can be chosen real, allowing topological structures beyond the conventional complex Berry-curvature framework \cite{PhysRevLett.118.156401, PhysRevLett.119.226801, PhysRevX.9.021013, Ahn_2019, Park2021, PhysRevB.108.125101, PhysRevB.103.224523, PhysRevLett.118.056401, PhysRevLett.125.126403, PhysRevB.106.L121118}. In particular, isolated two-band subspaces in such systems can carry a nontrivial Euler class, a topological invariant characterizing the winding structure of real Bloch wave functions \cite{PhysRevX.9.021013, Bouhon2020, doi:10.1126/science.aau8740}. Euler topology has attracted significant attention due to its connection with unconventional band degeneracies, fragile topology, and non-Abelian topology in crystalline materials \cite{PhysRevX.9.021013, doi:10.1126/science.adf9621, PhysRevLett.124.146801, Jiang2021, PhysRevLett.128.246601, PhysRevLett.129.263604, Qiu2023, PhysRevLett.130.083601, PhysRevLett.128.244302, Sun2022, Zhang2022, Chen2022, Noh2020, Wu2022, doi:10.1126/science.aay3183, PhysRevLett.112.066402, Chen2019, PhysRevLett.125.033901, Guo2021, Peng2022, PhysRevLett.133.196603, 3pnm-76hh}.
A fundamental distinction, however, exists between Euler topology and conventional Chern topology. While Chern topology manifests directly through the Berry curvature of an individual band, the Euler class is intrinsically collective and is defined only for a real two-band subspace. At the same time, many experimentally accessible responses, particularly Fermi-surface transport phenomena, are governed by the quantum geometry of individual bands. This raises a fundamental question: can a collective two-band topology impose unavoidable constraints on the geometry of its constituent bands? Resolving this question is particularly important in $\mathcal{I}_{st}$-symmetric systems, where the Berry curvature vanishes identically and conventional topological transport signatures are absent.

Previous works have established geometric relations within non-Abelian two-band manifolds, including bounds relating Euler curvature and the non-Abelian quantum metric \cite{PhysRevB.109.L161111}. However, these relations remain formulated entirely at the level of collective two-band geometry, leaving open whether real-band topology directly constrains measurable single-band observables. Establishing such a connection would reveal a new mechanism by which collective topology enforces irreducible geometric structure at the level of individual Bloch bands.


In this work, we identify the symmetry mechanism by which a collective Euler-geometric constraint is inherited by each constituent band. We show that the Euler curvature imposes a universal pointwise lower bound on the quantum metric of each individual band. Remarkably, although the Euler class is defined only for the collective two-band manifold, it enforces a finite and irreducible quantum metric for each constituent band individually. Our result therefore establishes a direct correspondence between collective real-band topology and single-band quantum geometry. This implies that in real two-band systems with chiral symmetry, Euler curvature necessarily leaves a measurable geometric signature on each nondegenerate constituent band. A particularly important realization of this physics occurs near band touching points, carrying Euler charge. Such band structures naturally arise in graphene, bilayer graphene, and most notably twisted bilayer graphene, where chiral symmetry plays a well-documented role in organizing the low-energy band structure  \cite{PhysRevLett.107.086801, 3pnm-76hh, PhysRevB.108.L121405, RevModPhys.81.109, Hatsugai_2013, PhysRevB.106.L121118, PhysRevLett.122.106405}. 
We demonstrate that the quadratic band touching in AB-BLG, characterized by Euler number $\pm 1$, generates a robust and topologically constrained quantum metric concentrated near the valleys of each band. This topology-enforced quantum geometry produces an enhanced nonlinear valley Hall response, providing an experimentally accessible signature of the underlying Euler topology.

To establish these results, we first derive a general geometric constraint relating the Euler curvature of a real two-band subspace to the quantum metric of the constituent bands. We then verify this bound numerically using a minimal model hosting quadratic band touchings and contrast it with Euler-trivial nodal-line systems, where the quantum metric can be tuned arbitrarily small. Finally, we apply our theory to bilayer graphene using realistic \textit{first-principles} density functional theory calculations [see Supplementary Material (SM)] and demonstrate how Euler topology enforces irreducible Fermi-surface quantum geometry, leading to enhanced nonlinear responses near the valleys of AB-BLG.

\begin{figure}[t!]
	\centering
	\includegraphics[width= \linewidth]{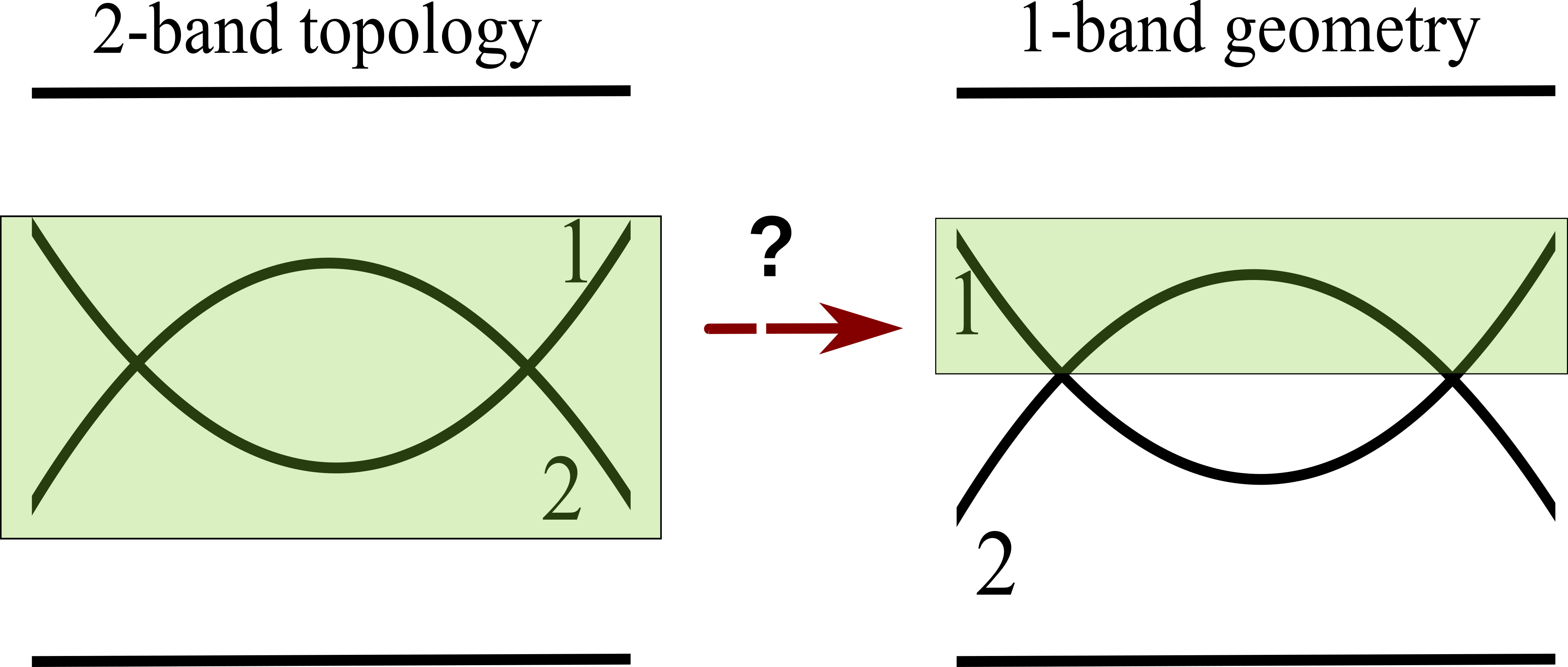}
\caption{Schematic illustration of the motivating question i.e, the relation between collective two-band topology and single-band quantum geometry. The left panel shows a collective two-band subspace, admitting Euler topology under $\mathcal{I}_{st}$ symmetry. The right panel shows the same bands sorted by energy, for which single-band quantum geometry is instead well defined. The figure poses the question of how the topology of the two-band subspace constrains the geometry of its constituent bands.}
	\label{fig0}
\end{figure}

\section{Theory}
We consider a system possessing space–time inversion symmetry $\mathcal{I}_{st}$, realized either as $\mathcal{PT}$ for spinless systems or $\mathcal{C}_2\mathcal{T}$ for spinful and spinless systems. 
In a suitable basis, $\mathcal{I}_{st}=K$ ($K$ denotes complex conjugation), allowing the Bloch Hamiltonian and wavefunctions to be chosen real. 
We focus on an isolated two-band subspace with eigenstates $\ket{u_{1,2}(\mathbf{k})}$ and energies $E_{1,2}(\mathbf{k})$, separated from all other bands over a region of the Brillouin zone (BZ), as schematically illustrated in Fig.~\ref{fig0}. 
Because of the reality condition imposed by $\mathcal{I}_{st}$ symmetry, these bands form a real two-band manifold supporting Euler topology.

The non-Abelian quantum geometric tensor (QGT) associated with the two-band subspace is defined as
\begin{equation}
\mathcal{Q}_{ij}^{mn}(\mathbf{k})
=\bra{\partial_{k_i}u_m}(1-P)\ket{\partial_{k_j}u_n},
\label{nonAbelian-QGT}
\end{equation}
where $P = \ket{u_1}\bra{u_1} + \ket{u_2}\bra{u_2} $ is the projector onto the two-band subspace, $\{m,n\}\in\{1,2\}$, and $\{i,j\}\in\{x,y\}$ \cite{PhysRevB.81.245129,PhysRevLett.126.246801,PhysRevB.109.L161111}. 
The real part of $\mathcal{Q}_{ij}^{mn}$ defines the non-Abelian quantum metric, 
$ g_{ij}^{mn}(\mathbf{k}) = \mathrm{Re}\, \mathcal{Q}_{ij}^{mn}(\mathbf{k})$.
In the presence of $\mathcal{I}_{st}$ symmetry, the two-band subspace admits an $O(2)$ gauge freedom, under which only the trace combination, 
$ g_{ij}^{\mathrm{NA}}=g_{ij}^{11}+g_{ij}^{22}$ remains gauge invariant. 
Individually, $g_{ij}^{11}$ and $g_{ij}^{22}$ are not invariant within a degenerate two-band manifold. 
However, an additional constraint emerges when the two bands are related by chiral symmetry $\mathcal{C}$ satisfying
$\{\mathcal{C},H(\mathbf{k})\}=0$, and $\mathcal{C}^2=1.$
The chiral symmetry connects the two eigenstates through
$\ket{u_2(\mathbf{k})}=\mathcal{C}\ket{u_1(\mathbf{k})}$.
Assuming a momentum-independent chiral operator, $\mathcal{C}$ preserves the two-band subspace and commutes with $(1-P)$. 
Consequently, the diagonal components of the non-Abelian quantum metric become identical (see SM for more detail),
\begin{equation}
g_{ij}^{11}(\mathbf{k})=g_{ij}^{22}(\mathbf{k})\equiv g_{ij}^{\mathrm{band}}(\mathbf{k}).
\label{chiral-equality}
\end{equation}

Away from nodal degeneracies, where $E_1(\mathbf{k})\neq E_2(\mathbf{k})$, the two bands become isolated and non-degenerate. 
In this regime, the continuous $O(2)$ gauge freedom reduces to discrete sign changes, rendering $g_{ij}^{\mathrm{band}}(\mathbf{k})$ individually gauge invariant and therefore physically observable. 
Equation~\eqref{chiral-equality} thus establishes that the constituent bands possess identical local quantum geometry.

In addition to the quantum metric, real two-band systems support another geometric quantity known as the Euler curvature $EC(\mathbf{k})=\mathcal{Q}_{xy}^{12}-\mathcal{Q}_{xy}^{21}$,
which characterizes the topology of the real two-band manifold \cite{PhysRevX.9.021013}. 
Unlike the metric trace, the Euler curvature changes sign under orientation-reversing $O(2)$ transformations and is therefore invariant only under $SO(2)$ rotations of the eigenstate frame. 
Its magnitude,
$|EC(\mathbf{k})|,$ however, is fully gauge invariant and experimentally meaningful.

A geometric relation between Euler curvature and the non-Abelian metric was recently established in Ref.~\cite{PhysRevB.109.L161111},
\begin{equation}
\sqrt{\det\big(g^{\mathrm{NA}}(\mathbf{k})\big)}\ge
|EC(\mathbf{k})|.
\label{BJ-bound}
\end{equation}
Importantly, Eq.~\eqref{BJ-bound} is formulated entirely at the level of the collective two-band manifold. 
Since experimentally accessible transport phenomena are typically governed by the geometry of individual bands near the Fermi surface, it remains unclear whether collective real-band topology imposes direct constraints on single-band observables.

Using the semi-definite positivity of the metric tensor together with the arithmetic–geometric mean inequality,
$\frac{1}{2}\mathrm{Tr}\,g^{\mathrm{NA}}\ge\sqrt{\det g^{\mathrm{NA}}},$
and combining Eq.~\eqref{BJ-bound} with the chiral constraint Eq.~\eqref{chiral-equality}, we obtain (see SM for detail)
\begin{equation}
\mathrm{Tr}\big(g^{\mathrm{band}}(\mathbf{k})\big)\ge|EC(\mathbf{k})|.
\label{CM-bound}
\end{equation}
Here the trace is taken over the Cartesian indices $i,j\in\{x,y\}$ and the index $\textit{band}$ can be $1~or~2$. 
Equation~\eqref{CM-bound} is a pointwise geometric constraint that holds locally at every momentum point in the BZ.
Equation~\eqref{BJ-bound} constrains only the collective non-Abelian metric, $g^{\mathrm{NA}}_{ij}=g^{11}_{ij}+g^{22}_{ij}$, and therefore does not by itself yield a constraint on an energy-resolved single-band observable. Obtaining such a bound requires a physical condition that fixes how the collective metric is distributed between the two constituent bands. Chiral symmetry provides precisely this condition: it enforces the equal partition $g^{11}_{ij}=g^{22}_{ij}$ [Eq.~\eqref{chiral-equality}], thereby converting the collective Euler-geometric bound into the band-resolved relation in Eq.~\eqref{CM-bound}. 

Our result establishes a direct correspondence between collective real-band topology and single-band quantum geometry. This reveals a fundamental distinction between Euler and Chern topology. In Chern systems, topology manifests directly through the Berry curvature of an isolated band. By contrast, Euler topology is intrinsically collective and lacks an immediate single-band topological response. Equation~\eqref{CM-bound} resolves this disconnect by showing that collective real-band topology necessarily constrains the quantum geometry governing single-band Fermi-surface phenomena when chiral symmetry is present. This connection is particularly significant experimentally, since transport responses are often governed by single-band Fermi-surface geometry, whereas optical probes access collective inter-band wavefunction structure. Our result therefore provides a route to probe Euler topology through measurable single-band geometric responses in $\mathcal{I}_{st}$-symmetric systems with vanishing Berry curvature. We also emphasize that Eq.~\eqref{CM-bound} is intrinsically a pointwise statement. A nonzero Euler class obstructs gapping the subspace under $\mathcal{I}_{st}$ symmetry, so the bands necessarily touch and Brillouin-zone integrals of $\mathrm{Tr}\,g^{\mathrm{band}}$ diverge.
The local quantum geometry is therefore the natural level at which collective Euler topology constrains individual bands, and is precisely the quantity governing Fermi-surface transport.

Before proceeding to numerical verification, we emphasize two important points.
\begin{enumerate}

\item[(i)] 
While $\mathcal{I}_{st}$ symmetry is ubiquitous in many crystalline systems, chiral symmetry often emerges as an effective low-energy symmetry near band-degeneracy points. In two-dimensional $\textbf{k.p}$ descriptions around such nodes, the Hamiltonian is typically governed by two Pauli matrices, while the remaining Pauli matrix naturally acts as the chiral operator in an appropriate basis. Since transport phenomena predominantly probe states near the Fermi surface, the chiral-symmetric regime becomes especially relevant when the chemical potential lies close to the band degeneracy, where quantum geometry is strongly enhanced. Importantly, such $\mathcal{I}_{st}$-protected band touchings generically carry nontrivial local Euler charge, making them natural platforms for realizing topology-enforced single-band quantum geometry.
The chiral regime is relevant to a broad class of graphene-based systems, including monolayer graphene, bilayer graphene, and twisted bilayer graphene, where chiral symmetry provides a well established framework for understanding their low-energy electronic structure \cite{RevModPhys.81.109, Hatsugai_2013, PhysRevB.106.L121118, PhysRevLett.122.106405}.

\item[(ii)] 
The geometric constraint in Eq.~\eqref{CM-bound} holds in the presence of $\mathcal{I}_{st}$ symmetry, which enforces the Berry curvature to vanish identically throughout momentum space. The single-band quantum metric therefore provides a purely geometric probe of Euler topology independent of any Chern-type response, enabling access to topological structure even when Berry-curvature-driven transport signatures are forbidden by symmetry.

\end{enumerate}

These considerations establish both the physical relevance of the symmetry setting and the experimental accessibility of the topology-enforced geometric constraint derived above.

\begin{figure}[t!]
	\centering
	\includegraphics[width= \linewidth]{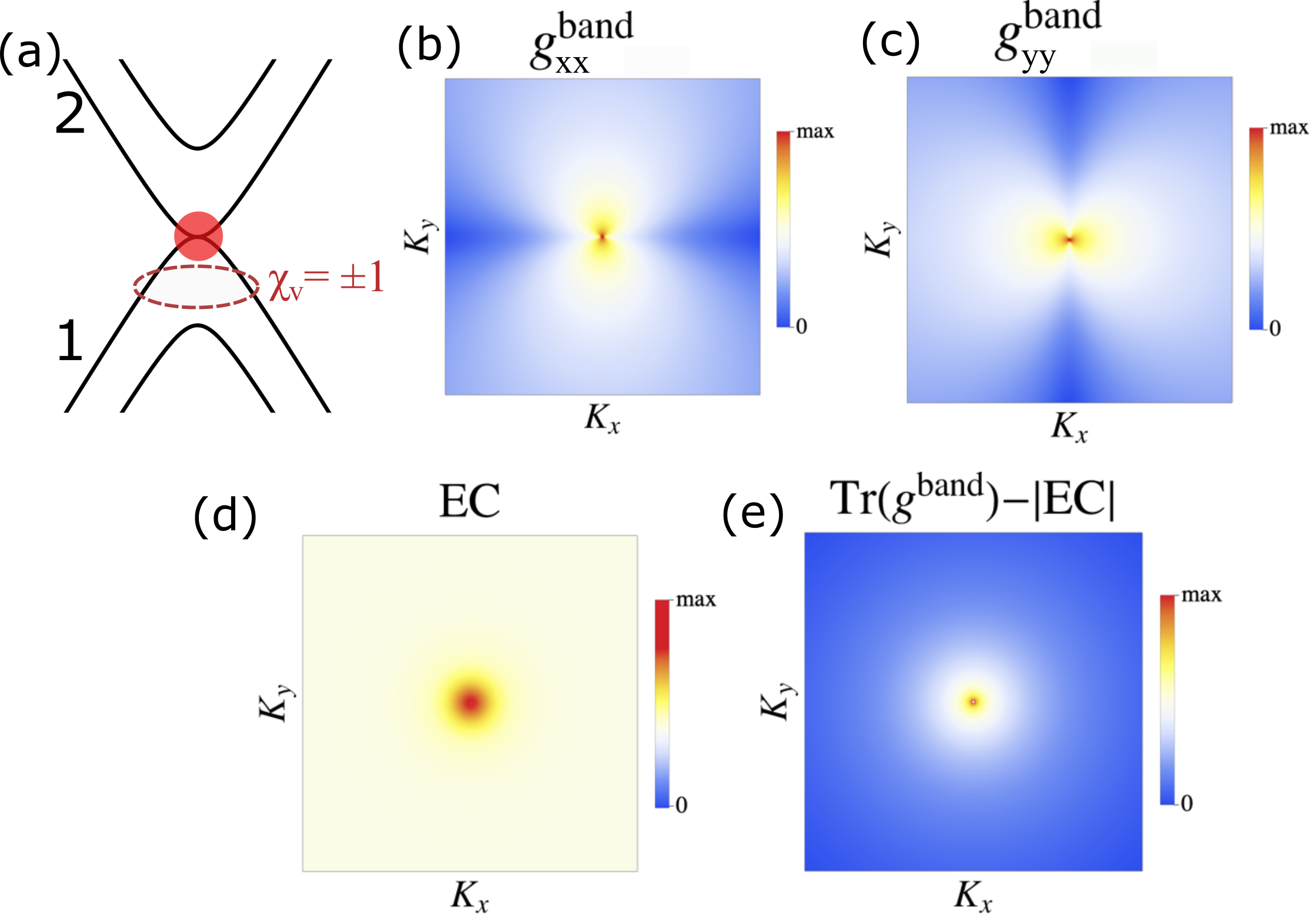}
\caption{Euler curvature (EC) and Quantum metric (QM) for 
(a) a quadratic band touching (AB graphene).
 (b-c) Band resolved quantum metric $g_{xx}$ and $g_{yy}$ for one of the middle two bands. 
 (d) EC for the middle two bands. 
 (e) Numerical proof of geometric bound. i.e, $Tr[g^{band}(\mathbf{k})]-|EC(\mathbf{k})| \ge 0$.
 Colors are displayed on a logarithmic scale to enhance contrast.}
	\label{fig1}
\end{figure}

\section{Model Hamiltonian and Numerical Verifications}
We first illustrate the geometric bound using a minimal model hosting a quadratic band touching (QBT), capturing the low-energy physics of AB-stacked bilayer graphene near the valleys. The Hamiltonian is given by
\begin{equation}
H(\mathbf{k}) = v_f (k_x \sigma_x \tau_0 + k_y \sigma_y \tau_0) + \frac{t}{2}(\sigma_x \tau_x + \sigma_y \tau_y),
\end{equation}
where $\sigma_i$ and $\tau_i$ are Pauli matrices acting on the sublattice and layer degrees of freedom, respectively. 
The system respects space–time inversion symmetry with $\mathcal{I}_{st}=K\sigma_x\tau_x$, satisfying $\mathcal{I}_{st}^2=+1$, allowing the Hamiltonian to be chosen real. Consequently, the two middle bands form a real two-band subspace with nontrivial Euler topology. The Hamiltonian also possesses chiral symmetry $C=\sigma_z\tau_0$ satisfying $\{C,H(\mathbf{k})\}=0$. This enforces a spectrum symmetric about zero energy and relates the middle bands via $|u_2\rangle = C |u_1\rangle$. 
Near $\mathbf{k}=0$, the dispersion is quadratic, forming a QBT with local Euler number around the valley, $\chi_v=\pm 1$. 
This system provides a natural platform to test our topology–geometry relation.

Figure~\ref{fig1} presents the numerical evaluation of the relevant geometric quantities. 
Fig.~\ref{fig1} (b) and (c) show the quantum metric components $g_{xx}$ and $g_{yy}$ for one of the middle bands.
Both components exhibit pronounced peaks near the quadratic band touching, signaling strong local quantum geometry.
Fig.~\ref{fig1} (d) shows the Euler curvature $EC$ corresponding to the middle two-band subspace, which is sharply concentrated around the touching point, reflecting the vortex structure associated with the Euler class. 
Most importantly, Fig.~\ref{fig1} (e) directly verifies the geometric inequality derived above by plotting $Tr[g^{band}(\mathbf{k})]-|EC(\mathbf{k})|$, which remains non-negative throughout the momentum region considered.
This numerically confirms that the local quantum metric of an individual band is bounded from below by the Euler curvature of the two-band subspace. 
The concentration of both quantities near the valleys further indicates that the topology-enforced geometry naturally localizes around the quadratic band touching, providing a microscopic mechanism for enhanced geometric responses.

To highlight the role of the two-band topology, we contrast this with an \textit{Euler-trivial} $\mathcal{I}_{st}$- and chiral-symmetric two-band nodal line model in two dimension,
\begin{equation}
H(\mathbf{k}) =  (k^2 + m)\sigma_x + \delta \sigma_y,
\end{equation}
where $k^2 = k_x^2 + k_y^2$, $\sigma_i$ ($i=x,y$) act in the band basis, $m$ controls the band inversion, and $\delta$ opens a gap along the nodal line. In this model $\mathcal{I}_{st} = K \sigma_x$ and $C=\sigma_z$.
When $m<0$ and $\delta=0$, the system hosts a nodal circle at $k_0=\sqrt{-m}$. 
A finite $\delta$ gaps the nodal line. For this trivial Euler nodal line model, the trace of the quantum metric for one of the bands is (see SM for detail); 
\begin{equation}
Tr[g_{ij}] =\frac{\delta^2 k^2}{\big((k^2+m)^2+\delta^2\big)^2}
\end{equation}
In the nodal-line limit i.e, $\delta=0$, the quantum metric vanishes identically, $Tr[g_{ij}]=0$. A finite $\delta$ generates a peak in the quantum metric near the gaped nodal circle. However, in the large-gap limit i.e, $\delta \gg |k^2+m|$, the metric behaves as
$Tr[g_{ij}] \approx \frac{k^2}{\delta^2}$,
which becomes arbitrarily small as $\delta$ increases. 
This behavior contrasts sharply with the Euler-nontrivial QBT case, where the topology of the two-band subspace enforces an irreducible amount of quantum geometry in the individual bands. Thus, while the quantum metric in Euler-trivial systems can be tuned to vanish by parameter tuning of the system, the Euler topology protects a finite geometric content that cannot be removed by smooth parameter deformations under $I_{st}$ symmetry.

\begin{figure}[t!]
	\centering
	\includegraphics[width= \linewidth]{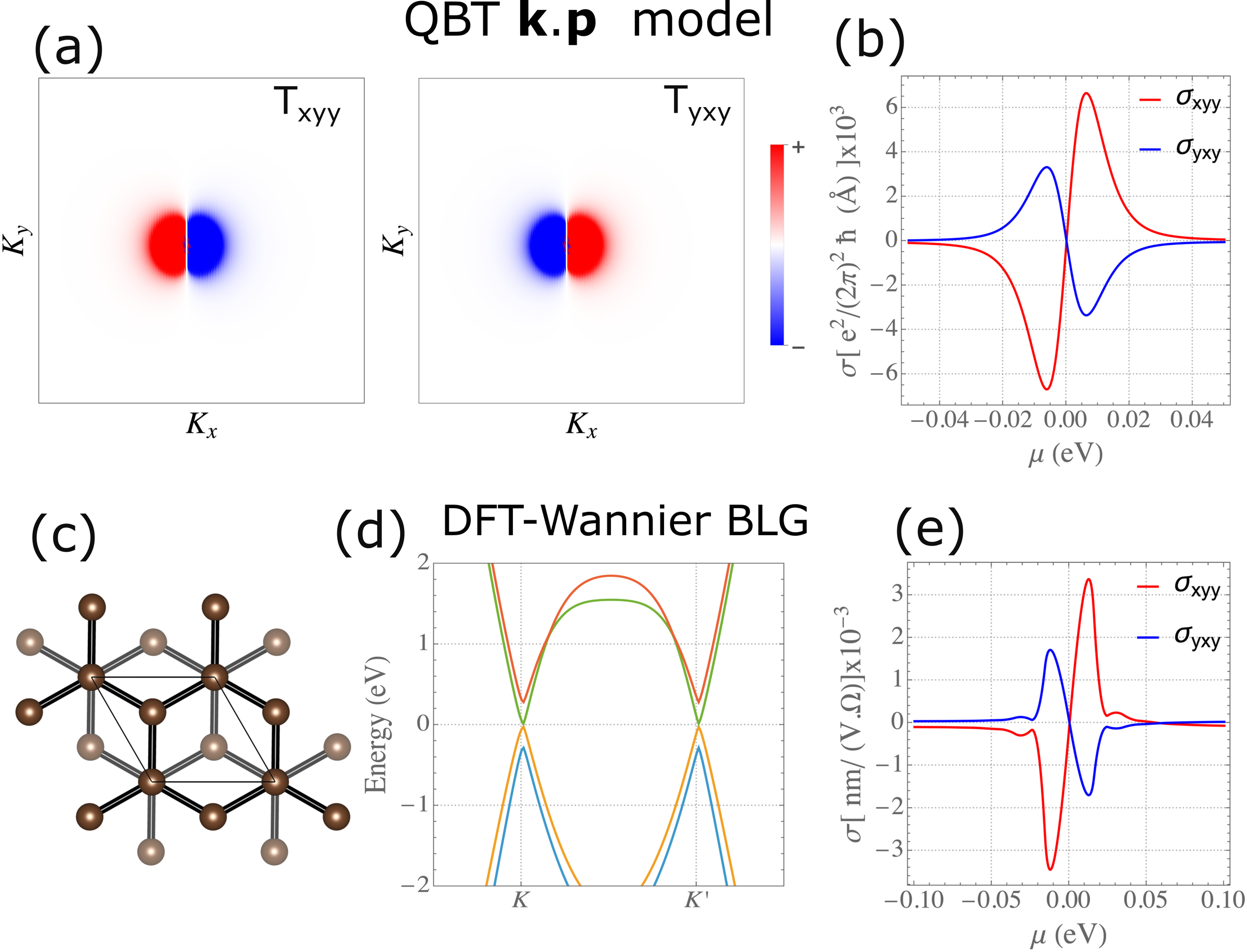}
\caption{Topology-enforced quantum metric dipole and nonlinear Hall response.
(a) Quantum metric dipole components $T_{xyy}$ and $T_{yxy}$ for the quadratic band touching (QBT) model near the $K$ valley, showing pronounced peaks at the band touching point where the Euler curvature $EC$ and quantum metric $g_{ij}$ are concentrated. 
(b) $\sigma_{xyy}$ and $\sigma_{yxy}$ as functions of chemical potential $\mu$ for the QBT model, exhibiting strong enhancement around the degeneracy due to the topology-constrained geometric structure. 
For this calculations, we use $v_f=1~\mathrm{eV\,\AA}$, $t=1~\mathrm{eV}$  
(c) Lattice structure of AB-stacked bi-layer graphene (AB-BLG).
(d) Band structure of AB-BLG computed using DFT. 
(e) Corresponding valley-resolved nonlinear Hall conductivities $\sigma_{xyy}$ and $\sigma_{yxy}$ near the $K$ valley, confirming the robustness of the mechanism in realistic materials. 
Here we note that metric dipole is an axial vector and net contribution becomes zero if three fold rotation ($C_3$) symmetry is present. We minutely break the ($C_3$) in the QBT $\textbf{k.p}$ model by adding a ($C_3$) breaking term.
Also for the same reason, we include very small uniaxial strain (about $1\%$) in AB-BLG.}
	\label{fig2}
\end{figure}

\section{Physical Consequences and Material Realization}
Equation~\eqref{CM-bound} implies that Euler-nontrivial systems necessarily host finite and strongly structured single-band quantum geometry.  Since many Fermi-surface transport phenomena are governed directly by the quantum metric, the topology-enforced geometry derived above naturally generates enhanced nonlinear responses even in the absence of Berry curvature.
Among such responses, a particularly important example is the quantum-metric-dipole-induced nonlinear Hall effect, whose conductivity tensor is given by 
\begin{equation}
    \sigma^{ijk}_{\mathrm{qm}} = -\frac{e^3}{\hbar} \sum_n \int [d\mathbf{k}]\, T^{ijk}_n f_0
    \label{sigma}
\end{equation}
where $T^{ijk}_n = \partial_i G^{jk}_n - \frac{1}{2}(\partial_j G^{ik}_n + \partial_k G^{ij}_n$) is the metric dipole defined from the band-energy normalized quantum metric tensor $G^{ij}_n$ of $n^{th}$ band and $f_0$ is the Fermi-Dirac distribution function evaluated at the unperturbed band energy \cite{https://doi.org/10.1002/advs.202514818}. Since $T^{ijk}_n$ involves momentum-space gradients of the band-normalized quantum metric, a sharply peaked metric of height $g_{\mathrm{peak}}$ and width $\Delta k$ yields $|T|\sim g_{\mathrm{peak}}/\Delta k$. 
The nonlinear response is therefore highly sensitive to topology-enforced geometric localization near band degeneracies.

As such, for the Euler-nontrivial QBT model relevant to AB-stacked bilayer graphene, the topology-enforced concentration of quantum geometry near the touching point produces sharply enhanced metric dipole components $T_{xyy}$ and $T_{yxy}$ [Fig.~\ref{fig2}(a)].
Consequently, the nonlinear Hall conductivities $\sigma_{xyy}$ and $\sigma_{yxy}$ exhibit strong enhancements as the chemical potential approaches the band touching, directly reflecting the topology-induced geometric amplification [see Fig.~\ref{fig2}(b)]. 
This establishes a clear microscopic link between Euler topology and nonlinear transport.
To further substantiate this connection in realistic systems, we perform first-principles calculations for bilayer graphene and construct a Wannier-based Hamiltonian [see Fig.~\ref{fig2}(c-e)]. 
The resulting band structure and nonlinear conductivities reproduce the same enhancement near the valleys, confirming the robustness of our mechanism beyond minimal models.
While the total nonlinear Hall response cancels upon summing over the two valleys due to symmetry, a finite and measurable nonlinear \textit{valley} Hall response persists \cite{PhysRevLett.132.096302}. Additionally, very recently the nonlinear \textit{valley} Hall response is observed in non-local measurement setups \cite{He2026}.
Our results therefore identify Euler-topological materials as a general platform where collective real-band topology manifests directly through measurable single-band geometric transport responses.

\section{Discussion and Outlook}
When probing Berry-curvature-driven phenomena, one naturally selects a material with nontrivial Chern topology, since Chern topology guarantees finite Berry curvature on the relevant band. An analogous question arises for quantum-metric-driven transport: what topological class guarantees a robust metric, rather than an accidental or fine-tuned one? Our result supplies the answer --- Euler-nontrivial materials --- providing a symmetry-based design principle for engineering strong quantum-geometric responses.

Several directions remain open. 
First, one may ask whether ``ideal Euler bands'' saturating Eq.~\eqref{CM-bound} can be engineered. Saturation requires an isotropic band metric together with equality in Eq.~\eqref{BJ-bound}, giving $\mathrm{Tr}\big[g^{\mathrm{band}}(\mathbf{k})\big] = \big|EC(\mathbf{k})\big|$, the real-band counterpart of the trace condition defining ideal Chern bands~\cite{Roy2014,Ledwith2020,Wang2021}; there the single-band geometry is fixed entirely by topology.
Second, in three-band $\mathcal{I}_{st}$-symmetric systems the Euler invariant reduces to a Pontryagin number carried by a momentum-space skyrmion texture~\cite{PhysRevB.103.205303}, and whether a symmetry can again fix the partition of the multiband metric remains open. Third, ultrafast optical probes may offer the most direct route, since the optical dipole transition reflects the topology of the two-band wave functions while the excited carriers probe the Fermi-surface geometry of the band in which they reside.

\appendix

\section{DFT computational details}
First principle calculations were carried out using projector augmented wave (PAW)\cite{PEBLOCH1994} formalism based on Density Functional Theory (DFT) as implemented in the Vienna ab-initio Simulation Package (VASP).\cite{Hafner1993,Joubert1999} 
The generalized-gradient approximation by Perdew-Burke- Ernzerhof (PBE)\cite{Joubert1999} was employed to describe the exchange and correlation. 
An energy cut-off of 500 eV is used to truncate the plane-wave basis sets. 
The Brillouin zone (BZ) is integrated using 15$\times$15$\times$1 $\Gamma-$centered k-mesh.
DFT-D2 method has been applied for Van der Waals forces correction. 
Tight-binding (TB) Hamiltonian for bi-layer graphene are constructed using maximally localized Wannier functions (MLWFs)\cite{mlwf1,mlwf2,mlwf3} obtained from Wannier90 package\cite{w90}. 
The transport quantities are calculated for bi-layer graphene using this Wannier TB Hamiltonian.

\section{Gauge invariance of relevant quantities}
The non-Abelian quantum geometric tensor (QGT) for the two target bands is defined as 
\begin{equation}
    \mathcal{Q}_{ij}^{mn}(\mathbf{k}) = \bra{\partial_{k_i} u_m} (1-P) \ket{\partial_{k_j} u_n},
    \label{nonAbelian-QGT}
\end{equation}
where $P = \ket{u_1(\mathbf{k})}\bra{u_1(\mathbf{k})} + \ket{u_2(\mathbf{k})}\bra{u_2(\mathbf{k})}$ is the projector onto the two-band subspace, $\{m,n\} \in \{1,2\}$, and $\{i,j\} \in \{x,y\}$.
In the two-band subspace, under space-time ($\mathcal{I}_{st}$) symmetry, $\mathcal{Q}_{ij}^{11} + \mathcal{Q}_{ij}^{22}$, i.e., the $\mathrm{Tr}[\mathcal{Q}]$, becomes the only gauge-invariant quantity under $O(2)$ gauge transformation as shown below. 

In the two-band subspace, we QGT is written as;
\begin{equation}
\begin{aligned}
\mathcal{Q} &=
\begin{pmatrix}
Q_{11} & Q_{12} \\
Q_{21} & Q_{22}
\end{pmatrix}
\end{aligned}
\end{equation}

Now, let us take a O(2) gauge transformation of $\mathcal{Q}$ as $\mathcal{Q'} = O \mathcal{Q} O^T$. Here $O$ represent the 2 by 2 real orthogonal matrix. So, $Tr[\mathcal{Q'}] =  Tr[O \mathcal{Q} O^T]   =  Tr[O^T O \mathcal{Q} ] =  Tr[\mathcal{Q} ]$. Therefor,  $Tr[\mathcal{Q}] = Q_{11} + Q_{22}$ is gauge invariant under $O(2)$ gauge transformation.
However, independently, $\mathcal{Q}_{ij}^{11}$ and $\mathcal{Q}_{ij}^{22}$ are not gauge invariant in this two-band subspace.

Additionally, $\mathcal{I}_{st}$ symmetric system also supports another quantity called Euler curvature,  $EC^{12}(\mathbf{k}) = Q_{xy}^{12} - Q_{xy}^{21} = \left[\nabla \times \bra{u_1(\mathbf{k})} \nabla \ket {u_2(\mathbf{k})}\right]_z $.
 Unlike the trace of the metric, the Euler curvature is invariant only under orientation-preserving $SO(2)$ transformations as shown below;

Let denote a matrix 
\begin{equation}
\begin{aligned}
\epsilon &=
\begin{pmatrix}
0 & -1 \\
1 & 0
\end{pmatrix}
\end{aligned}
\end{equation}

Then 
\begin{equation}
\begin{aligned}
\epsilon \mathcal{Q} &=
\begin{pmatrix}
- Q_{21} & - Q_{22} \\
Q_{11} & Q_{12}
\end{pmatrix}
\end{aligned}
\end{equation}

So the $Tr[\mathcal{\epsilon Q}] = Q_{12} - Q_{21} = Tr[A] $. i.e, we here assume $A= \mathcal{\epsilon Q} $. 

Now, we write 
\[
A' = \epsilon ~ \mathcal{Q'}  = \epsilon~ O \mathcal{Q}O^T     
\]

Then 
\begin{equation}
\mathrm{Tr}[A'] 
= \mathrm{Tr}\!\left(\epsilon\, O \mathcal{Q} O^T\right)
= \mathrm{Tr}\!\left(O^T \epsilon\, O \mathcal{Q}\right)
\end{equation}

Now, expressing $O$ as 

\[
O =
\begin{pmatrix}
O_{11} & O_{12} \\
O_{21} & O_{22}
\end{pmatrix}
\]
with $OO^T =1$, We have 

\begin{equation}
\begin{aligned}
O^T \epsilon O &=
\begin{pmatrix}
0 & -(O_{11}O_{22} - O_{12} O_{21} \\
O_{11} O_{22} - O_{12}O_{21} & 0
\end{pmatrix} \\
&= \epsilon\, \det(O)
\end{aligned}
\end{equation}

So, 
\begin{equation}
\begin{aligned}
\mathrm{Tr}[A'] 
&= \mathrm{Tr}\!\left(O^T \epsilon\, O\, \mathcal{Q}\right) \\
&= \mathrm{Tr}\!\left(\det(O)\, \epsilon\, \mathcal{Q}\right) \\
&= \det(O)\, \mathrm{Tr}\!\left(\epsilon\, \mathcal{Q}\right) \\
&= \det(O)\, \mathrm{Tr}[A]
\end{aligned}
\end{equation}

So $\mathrm{Tr}\![A] = Q_{12} - Q_{21} $ is gauge invariant under SO(2) gauge transformation.
To complete the analysis, we now show that individually $Q_{11}$ and $Q_{22}$
are not $SO(2)$ gauge invariant. Let us write the matrix for an $SO(2)$
rotation explicitly as
\begin{equation}
R =
\begin{pmatrix}
\cos \theta & \sin \theta \\
-\sin \theta & \cos \theta
\end{pmatrix}.
\end{equation}
Then from $Q'= R\,Q\,R^{T}$ we obtain
\begin{equation}
\begin{aligned}
Q_{11}' &= \cos^2\theta\, Q_{11} + \sin^2\theta\, Q_{22} \\
&\quad + \sin\theta\, \cos\theta\, (Q_{12} + Q_{21})
\end{aligned}
\end{equation}
and
\begin{equation}
\begin{aligned}
Q_{22}' &= \sin^2\theta\, Q_{11} + \cos^2\theta\, Q_{22} \\
&\quad - \sin\theta\, \cos\theta\, (Q_{12} + Q_{21}).
\end{aligned}
\end{equation}
Subtracting, the change in $Q_{11}$ under the rotation is
\begin{equation}
Q_{11}'-Q_{11}
=\sin\theta\Big[\sin\theta\,\big(Q_{22}-Q_{11}\big)
+\cos\theta\,\big(Q_{12}+Q_{21}\big)\Big],
\end{equation}
and similarly for $Q_{22}$. For generic $Q^{mn}_{ij}$ this vanishes only when
$\sin\theta=0$, i.e.\ $\theta=0,\pi$; any other solution would require the
fine-tuned condition
$\tan\theta=-(Q_{12}+Q_{21})/(Q_{22}-Q_{11})$, which is not a symmetry
statement. Hence $Q_{11}$ and $Q_{22}$ are not independently invariant under
continuous $SO(2)$ rotations within a degenerate two-band manifold.

At momenta where the two bands are non-degenerate,
$E_1(\mathbf{k})\neq E_2(\mathbf{k})$, the eigenbasis is no longer free to
rotate continuously: it is fixed up to the discrete transformations
$\ket{u_m}\rightarrow\pm\ket{u_m}$, corresponding precisely to
$\theta=0,\pi$ above. Since $Q^{mm}_{ij}$ is quadratic in $\ket{u_m}$, it is
manifestly invariant under these sign changes. The band-resolved quantum
metric $g^{\mathrm{band}}_{ij}(\mathbf{k})$ is therefore individually gauge
invariant, and hence physically observable, away from nodal degeneracies.

\section{Importance of Chiral symmetry}
Let us first define the chiral symmetry $\mathcal{C}$ as  $\mathcal{C}~H(k)~\mathcal{C}^{-1} = - H(k)$ and $\mathcal{C}^2=+1$.
Let us also assume a two bands system, one valance and one conduction bands (in some momenta two bands may be degenerate). 
Now we can choose a representation for $\mathcal{C}$ as  $\Gamma$ where $\Gamma$ is typically momentum independent Hermitian matrix that connect the eigen states of valence and conduction bands at a particular momenta. We often choose $\sigma_z$ for such symmetry representation in two band space. Let assume chiral relates relate valance ($\ket{u_1}$) and conduction ($\ket{u_2}$) bands eigen states as;

\begin{equation}
\begin{aligned}
\ket{u_2} = \Gamma \ket{u_1}
\end{aligned}
\end{equation}

The projector for these two bands, $P = \ket{u_1} \bra{u_1} + \ket{u_2} \bra{u_2}$, transforms under $\Gamma$ as $\Gamma P \Gamma^{-1} = P$, since $\Gamma \ket{u_1} = \ket{u_2}$ and $\Gamma \ket{u_2} = \Gamma^2\ket{u_1} = \ket{u_1}$, so projector maps to itself. 

So, 

\begin{equation}
\begin{aligned}
g_{ij}^{mn} & = Re [\bra{\partial_{k_i} u_m} (1-P) \ket{\partial_{k_j} u_n}] \\
&= Re [\bra{\partial_{k_i} u_m} ~\Gamma^2 ~ (1-P) ~\Gamma^2 ~  \ket{\partial_{k_j} u_n}] \\
& = Re [\bra{\partial_{k_i} (\Gamma~u_m)} (1-P) \ket{\partial_{k_j} (\Gamma~u_n)}] \\
\end{aligned}
\label{S13}
\end{equation}
 This shows that $g_{ij}^{11} = g_{ij}^{22} $ and $g_{ij}^{12} = g_{ij}^{21} $. This means that the quantum metric is same for the two bands at non-degenerate momenta due to chiral symmetry. 

 Our considered chiral symmetry may emerge near band-degeneracy points. For instance, in two dimensions, the low-energy two-band Hamiltonian around such points is typically spanned by $\sigma_x$ and $\sigma_y$, with $\sigma_z$ acting as an emergent chiral operator. Since transport measurements can generally probe states near band-degeneracy, which are hotspots of quantum geometry, the chiral-symmetric description is especially relevant for experimental studies in the context of quantum geometry.

 Equation~(\eqref{S13}) is formulated in terms of the projector $(1-P)$ onto states outside the two-band subspace. The quantity entering single-band response functions (as in Eq.~\eqref{sigma}, however, is the quantum metric of an individual band,
\begin{equation}
\tilde{g}^{11}_{ij}(\mathbf{k}) = \mathrm{Re}\left[\bra{\partial_{k_i} u_1} \big(1-\ket{u_1}\bra{u_1}\big)\ket{\partial_{k_j} u_1}\right],
\end{equation}
in which only the band itself is projected out. 
Decomposing
\begin{equation}
1-\ket{u_1}\bra{u_1} = (1-P) + \ket{u_2}\bra{u_2},
\end{equation}
and defining the intra-subspace connection
$a_i(\mathbf{k}) \equiv \braket{u_1|\partial_{k_i} u_2}$, which is real by $\mathcal{I}_{st}$ symmetry, orthonormalization of $\braket{u_1|u_2}=0$ gives $\braket{\partial_{k_i} u_1|u_2} = -a_i$.
Hence
\begin{equation}
\tilde{g}^{11}_{ij}(\mathbf{k})
= g^{\mathrm{band}}_{ij}(\mathbf{k}) + a_i(\mathbf{k})\,a_j(\mathbf{k}).
\label{eq:fullmetric}
\end{equation}
The additional contribution is a positive semi-definite matrix, so that
\begin{equation}
\mathrm{Tr}\big[\tilde{g}^{11}(\mathbf{k})\big]
\;\geq\; \mathrm{Tr}\big[g^{\mathrm{band}}(\mathbf{k})\big]
\;\geq\; \big|EC^{12}(\mathbf{k})\big| ,
\end{equation}
and the topology-enforced bound of Eq.~(5) applies directly to the physically measured single-band quantum metric.

\section{$\mathcal{I}_{st}$ and Chiral symmetric Euler trivial two bands model}
We consider an \textit{Euler-trivial} $\mathcal{I}_{st}$- and chiral-symmetric two-band nodal line model in two dimension,
\begin{equation}
H(\mathbf{k}) =  (k^2 + m)\sigma_x + \delta \sigma_y,
\end{equation}
where $k^2 = k_x^2 + k_y^2$, $\sigma_i$ ($i=x,y$) act in the band basis, $m$ controls the band inversion, and $\delta$ opens a gap along the nodal line. In this model $\mathcal{I}_{st} = K \sigma_x$ and $C=\sigma_z$.
When $m<0$ and $\delta=0$, the system hosts a nodal circle at $k_0=\sqrt{-m}$. 
A finite $\delta$ gaps the nodal line. For this trivial Euler nodal line model, the trace of the quantum metric for one of the bands is
\begin{equation}
Tr[g] =\frac{\delta^2 k^2}{\big((k^2+m)^2+\delta^2\big)^2}
\end{equation}
In the following, we provide a formal proof of the above expression.

The above two-band Hamiltonian can be written as;
\begin{equation}
H(\mathbf{k}) =  \mathbf{d(k).\sigma} 
\end{equation}

The quantum metric can be calculated from the formula 
\begin{equation}
g_{ij} = \frac{1}{4} \left( \partial_{k_i} \hat{d} \cdot \partial_{k_j} \hat{d} \right)
\end{equation}
Here, $\hat{\mathbf{d}} = \mathbf{d}/|\mathbf{d}|$ denotes the normalized vector in parameter space $\mathbf{k}$, where $|\mathbf{d}|$ is the magnitude of $\mathbf{d}$.

From our Hamiltonian, we have
\begin{equation}
d_1 = k_x^2 + k_y^2 + m, \quad d_2 = \delta, \quad d_3 = 0.
\end{equation}

The magnitude is given by
\begin{equation}
|\mathbf{d}| = \sqrt{(k^2 + m)^2 + \delta^2}.
\end{equation}

Using this, we obtain the quantum metric tensor
\begin{equation}
g_{ij} =
\frac{\delta^2}{\left[(k^2 + m)^2 + \delta^2\right]^2}
\begin{pmatrix}
k_x^2 & k_x k_y \\
k_x k_y & k_y^2
\end{pmatrix}.
\end{equation}

The trace of the quantum metric is therefore
\begin{equation}
\mathrm{Tr}[g] =
\frac{\delta^2 k^2}{\left[(k^2 + m)^2 + \delta^2\right]^2}
\end{equation}
In the nodal-line limit i.e, $\delta=0$, the quantum metric vanishes identically, $Tr[g_{ij}]=0$. A finite $\delta$ generates a peak in the quantum metric near the gapped nodal circle. However, in the large-gap limit i.e, $\delta \gg |k^2+m|$, the metric behaves as
$Tr[g] \approx \frac{k^2}{\delta^2}$,
which becomes arbitrarily small as $\delta$ increases. 
This behavior contrasts sharply with the Euler-nontrivial QBT case, where the topology of the two-band subspace enforces an irreducible amount of quantum geometry in the individual bands. Thus, while the quantum metric in Euler-trivial systems can be tuned to vanish by parameter tuning of the system, the Euler topology protects a finite geometric content that cannot be removed by smooth parameter deformations under $I_{st}$ symmetry.

\begin{acknowledgements}
This work was supported by Center for Nanophase Materials Sciences (CNMS), which is a US Department of Energy, Office of Science User Facility at Oak Ridge National Laboratory.
\end{acknowledgements}

 \bibliography{ref}
	\end{document}